\documentclass[aps,pra,reprint]{revtex4-2}
 \usepackage{amsmath}
\usepackage{txfonts}
\usepackage{graphicx}
\usepackage{dcolumn}
\usepackage{bm}
\usepackage{color}
\usepackage{braket}
\usepackage{bbm}
\usepackage{float}

\usepackage[colorlinks=true,linkcolor=blue,urlcolor=blue,
anchorcolor=blue,citecolor=blue,bookmarksnumbered]{hyperref}
 
\usepackage{amssymb}
\begin{document}
    \title{Geometry-Dependent Phonon Excitation near Conical Intersections in Dissipative Trapped Rydberg Ions}
\author{Wissal Guelfani$^1$, Abdessamad Belfakir$^1$, Herschel Rabitz$^2$ and Ahmed Ratnani$^1$}

\affiliation{$^1$ The UM6P Vanguard Center, Mohammed\, VI\, Polytechnic \,University \,(UM6P),  Rocade Rabat-Salé, 
\,Technopolis,\, 11103\, Morocco.\\$^2$ Department of  Chemistry, Princeton University, Princeton, NJ 08544, USA.}
\begin{abstract} How does the slope of a conical intersection influence vibronic dynamics in the presence of electronic relaxation? We investigate this question in a system of two trapped Rydberg ions, using a spin--phonon Hamiltonian and a Lindblad description of independent spontaneous emission. By continuously varying a state-independent force, we connect peaked and fully sloped intersection geometries. The initially unoccupied transverse vibrational mode exhibits a nonmonotonic response, with pronounced excitation at an intermediate slope. This enhancement occurs already in the coherent dynamics, and its correspondence with an increased participation ratio supports an interpretation in terms of multistate vibronic mixing. With spontaneous emission, both vibrational modes retain residual phonon populations after electronic relaxation, with maxima in approximately the same intermediate-slope region. These populations persist within the model because direct vibrational damping is neglected. Increasing the emission rate suppresses the enhancement while only weakly shifting its position over the range considered. The transverse-mode feature also survives changes in the initial vibrational preparation, although its magnitude varies substantially. Our results identify transverse phonon excitation as a potentially measurable signature of geometry-dependent vibronic dynamics that remains accessible after electronic relaxation. \end{abstract}

\maketitle
\section{Introduction}
Conical intersections (CIs) are degeneracies between adiabatic potential-energy surfaces that arise as functions of the nuclear coordinates \cite{yarkony1996diabolical,Baer,domcke2004conical}. In the vicinity of a CI, the Born--Oppenheimer approximation breaks down, and the electronic and nuclear degrees of freedom become strongly coupled \cite{hamm2012vibrational}. This nonadiabatic coupling enables rapid population transfer between electronic states and gives rise to geometric-phase effects \cite{bohm2003geometric,valahu2023direct,babikov2006photoelectron,stevens1984compact}. CIs therefore play an important role in many photochemical and biological processes, including radiationless relaxation, the photostability of DNA, vision, and photosynthesis \cite{barbatti2010relaxation,schoenlein1991first,Polli,hammarstrom2007coupled,robb2000computational}.

The direct investigation of molecular dynamics near a CI remains challenging \cite{mcfarland2014ultrafast,gherib2015mixed}. The relevant processes generally occur on femtosecond timescales and require both high temporal resolution and control over the initial nuclear wave packet \cite{jiang2025super,young2018roadmap,adachi2019probing, nunn2010ultrafast}. Moreover, the numerical treatment of realistic molecules is complicated by the large number of coupled electronic and nuclear degrees of freedom\cite{moiseyev2008laser,wallis2009conical}. Highly controllable quantum systems offer an alternative route in which effective electronic and vibrational degrees of freedom can be engineered to reproduce the essential structure of a CI. {Simplified models involving a small number of electronic states and vibrational modes can nevertheless provide insight into elementary mechanisms near CIs, such as nonadiabatic population transfer and geometric-phase interference \cite{gambetta2021exploring,belfakir2026exploring,ChaudharyNathLi2024}.} CI Hamiltonians and their associated geometric effects have consequently been investigated using quantum simulators based on trapped ions and circuit quantum electrodynamics \cite{valahu2023direct,whitlow2023quantum,wang2023observation,ismail2002ultrafast}. 

A different approach was introduced by Gambetta \textit{et al.}, who first proposed engineering a CI directly in a system of two trapped Rydberg ions \cite{gambetta2021exploring}. In this platform, the effective electronic degrees of freedom are formed by Rydberg pair states, while the nuclear degrees of freedom are provided by the quantized motion of the ions. The interplay between the strong dipolar exchange interaction of the Rydberg states and their state-dependent trapping potentials generates two independent spin--phonon couplings. These couplings realize the minimal structure required for a CI: two
electronic states coupled through two independent vibrational
coordinates. Unlike molecular systems, where the dynamics typically occur on femtosecond and atomic-length scales, the corresponding dynamics in trapped Rydberg ions take place on microsecond and nanometer scales. Moreover, the position and shape of the CI can be controlled through the trapping parameters and external electric fields. This proposal showed that the geometric phase associated with the CI can produce destructive interference and inhibit the motion of the vibrational wave packet \cite{gambetta2021exploring,Levine2007, Yang2018}.

An alternative scheme for realizing a sloped CI with two trapped Rydberg ions was subsequently introduced in Ref.~\cite{belfakir2026exploring}. In this scheme, a laser-induced spin-dependent force and the spatial dependence of the Rydberg--Rydberg interaction couple two orthogonal vibrational modes to different electronic operators. The interaction also generates a state-independent force that tilts the average potential-energy surface, producing a sloped rather than a peaked CI. The coherent dynamics near this intersection exhibit wave-packet localization, tunneling between the adiabatic surfaces, and partial or complete revivals depending on the initial position of the wave packet and the initially populated surface \cite{belfakir2026exploring}. More recently, a tunable CI was proposed using a static electric field applied to a single trapped Rydberg ion, with the resulting dynamics exhibiting geometric-phase-induced wave-packet confinement and strong interionic entanglement~\cite{BELFAKIR2026170617}. Engineered CIs have also been shown to provide a resource for the directional control of motional wave packets in trapped Rydberg ions \cite{hdxg-fg74}. More recently, dissipative simulations incorporating an anharmonic Morse 
tuning coordinate \cite{Morse1929,DongLemusFrank2002,BelfakirHassouni2020} have further shown that nuclear anharmonicity can
qualitatively modify the vibronic dynamics and their signatures in
two-dimensional electronic--vibrational spectroscopy~\cite{Li2026Nonadiabatic}.

Dissipative vibronic dynamics near an engineered peaked CI have recently been investigated in trapped Rydberg ions~\cite{ChaudharyNathLi2024}. The latter demonstrated that spontaneous emission can substantially modify the coupled electronic and vibrational motion near the intersection. The corresponding open-system dynamics near a sloped CI, however, remain largely unexplored. In particular, it is not known how the state-independent force responsible for tilting the adiabatic potential-energy surfaces modifies the phonon response in the presence of electronic decay. A comparison performed with identical spin--phonon couplings, initial conditions, and dissipation rates is therefore required to isolate the influence of the CI geometry. This question is particularly relevant because sloped CIs, characterized
by asymmetric potential-energy landscapes, are generally more
representative of intersections encountered in molecular systems than
the idealized symmetric peaked geometry~\cite{Yarkony_105,Lee_2007}.

Here, we extend the previously introduced Hamiltonian description
of a sloped CI in two trapped Rydberg ions
\cite{belfakir2026exploring} to an open-system setting.
{Following the effective treatment of
Rydberg-state relaxation in Ref.~\cite{ChaudharyNathLi2024},
we construct a Lindblad master equation with local single-ion
jump operators describing independent spontaneous emission
from the Rydberg state $\ket{r}$ to the ground state $\ket{g}$.
Intermediate decay channels are not resolved explicitly,
and collective radiative decay is neglected, while the coherent
interaction between the ions is retained in the Hamiltonian.} This
microscopic choice of jump operators allows the electronic population
to leave the CI subspace and provides a direct description of how
Rydberg-state decay affects the coupled vibrational motion. We compare
the resulting dynamics with those of the corresponding peaked
geometry and continuously vary the strength of the state-independent
force connecting the peaked and fully sloped limits.

{We find that the transverse-mode vibrational
response depends nonmonotonically on the CI slope.}  In the closed system, the population of the initially
unoccupied transverse mode exhibits a pronounced maximum at an
intermediate slope, showing that this geometry-dependent enhancement is already generated
by coherent vibronic dynamics. The accompanying enhancement
of the participation ratio supports its connection to increased
multistate vibronic mixing. In the open
system, both residual phonon populations develop maxima in
approximately the same intermediate region. Spontaneous emission
therefore reshapes the vibrational response and converts the preceding
vibronic dynamics into a persistent motional signature after the
electronic population has relaxed. The position of the transverse-mode
enhancement is weakly affected by the spontaneous-emission rate over the range considered,
although its magnitude decreases as the decay rate is increased.
These results establish the CI slope as a sensitive parameter of
open-system vibronic dynamics and identify the population of an
initially unoccupied transverse mode as a potentially measurable
signature of geometry-dependent energy transfer.

The remainder of this paper is organized as follows. In
Sec.~\ref{sec:model}, we recall the effective Hamiltonian describing
the engineered CI, characterize its adiabatic potential-energy
surfaces, and construct the Lindblad description of independent
spontaneous emission from the two Rydberg ions. In
Sec.~\ref{sec:dynamics}, we analyze the coherent and dissipative
vibronic dynamics near the fully sloped CI. In
Sec.~\ref{sec:geometry}, we compare the peaked and sloped geometries
and investigate the continuous dependence of the phonon response on
the CI slope. In Sec.~\ref{sec:robustness}, we examine the robustness
of the geometry-dependent enhancement against variations of the
initial vibrational state and the spontaneous-emission rate. Finally, Sec.~\ref{conclusions} summarizes our main findings and
outlines possible directions for future work.

\section{Model and Equations of Motion}
\label{sec:model}
\subsection{Hamiltonian}

\begin{figure}
\centering
\includegraphics[width=\linewidth]{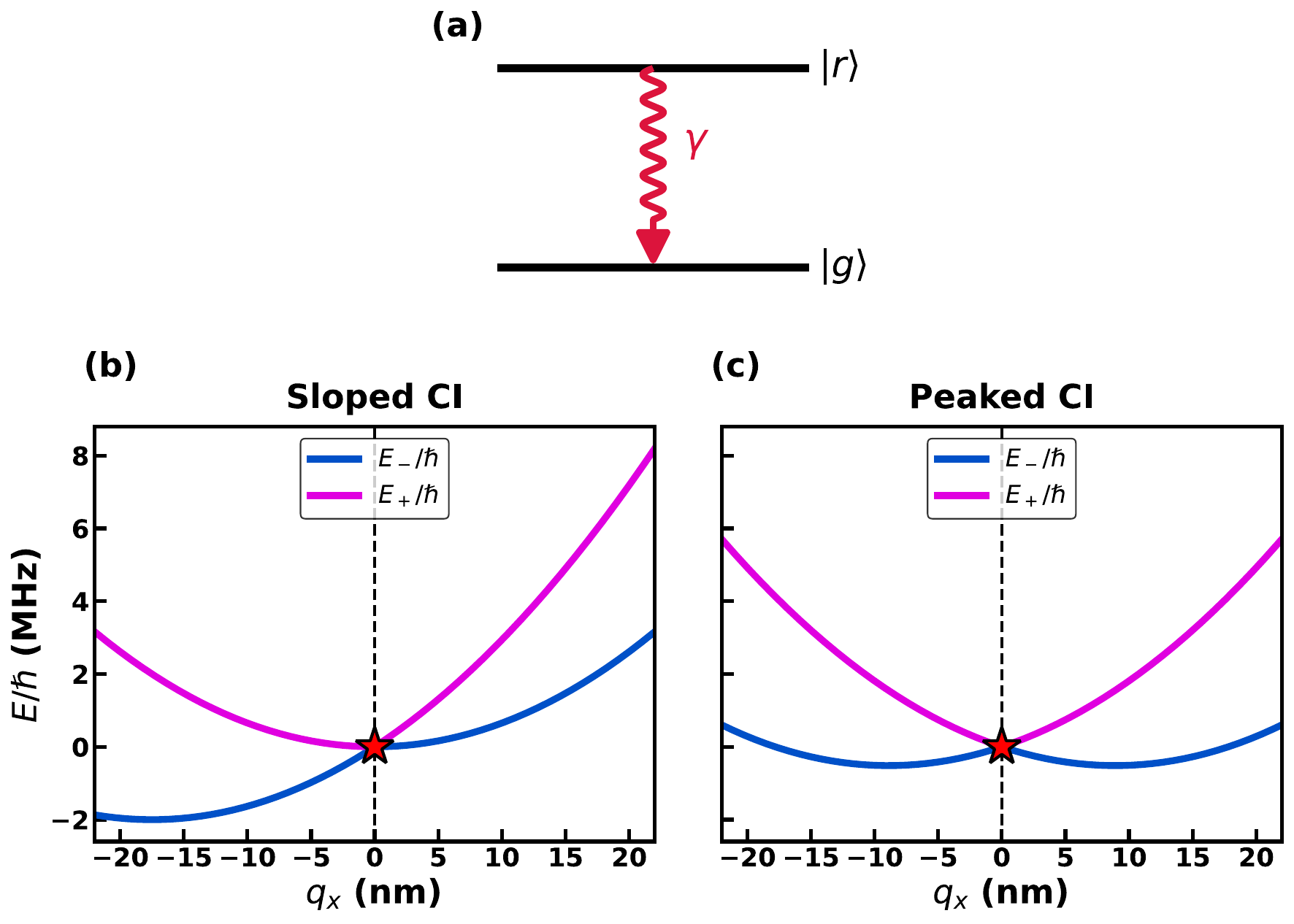}
\caption{Illustration of the electronic decay channel and adiabatic
potential-energy curves.
(a) Effective internal states of each ion, showing spontaneous
emission from the Rydberg state \(\ket{r}\) to the ground state
\(\ket{g}\) at rate \(\gamma\).
(b) One-dimensional cuts through the adiabatic potential-energy
surfaces \(E_{\pm}\) along the breathing coordinate \(q_x\), at
\(Q_y=0\), for the sloped CI.
(c) Corresponding cuts for the peaked CI.
The blue and magenta curves represent the lower and upper adiabatic
energies, respectively.The red stars and vertical dashed lines indicate the CI position at
\(q_x=0\).
}
\label{fig:physical_setup}
\end{figure}

We consider the scheme introduced in Ref.~\cite{belfakir2026exploring}, in which a sloped CI is engineered using two Rydberg ions of mass $m$ confined in a linear Paul trap. Each ion is modeled as an effective two-level system with a ground state \(\ket{g}\) and a Rydberg state \(\ket{r}\), as shown in
Fig.~\ref{fig:physical_setup}(a). The ions are coherently driven by a standing-wave laser field and interact through a long-range Rydberg--Rydberg interaction ~\cite{belfakir2026exploring}. Their motion is described by two orthogonal vibrational coordinates: the relative, or breathing, coordinate \(q_x\) and the center-of-mass coordinate \(Q_y\).

Under the antiblockade condition, the relevant electronic dynamics are restricted to the subspace spanned by the symmetric single-excitation state
\begin{equation}
\ket{+}=\frac{\ket{rg}+\ket{gr}}{\sqrt{2}}
\end{equation}
and the doubly excited Rydberg state \(\ket{rr}\). Within this subspace, we define
\begin{equation}
S_0=\ket{+}\bra{+}+\ket{rr}\bra{rr}.
\label{eq:S0}
\end{equation}

\begin{equation}
S_x=\ket{+}\bra{rr}+\ket{rr}\bra{+}.
\label{eq:Sx}
\end{equation}

\begin{equation}
S_z=\ket{rr}\bra{rr}-\ket{+}\bra{+}.
\label{eq:Sz}
\end{equation}

The effective Hamiltonian is given by
\begin{equation}
H=H_{\mathrm{kin}}+H_{\mathrm{el}},
\label{eq:total_coordinate_hamiltonian}
\end{equation}
where
\begin{equation}
H_{\mathrm{kin}}
=
\left(
-\frac{\hbar^2}{2\mu}\nabla_{q_x}^{2}
-\frac{\hbar^2}{2M}\nabla_{Q_y}^{2}
\right)\otimes S_0,
\label{eq:kinetic_hamiltonian}
\end{equation}
where \(\hbar\) is the reduced Planck constant, while
\(\mu=m/2\) and \(M=2m\) denote the reduced and total masses of the
two-ion system, respectively~\cite{belfakir2026exploring}. The coordinate-dependent electronic Hamiltonian reads
\begin{equation}
H_{\mathrm{el}}(q_x,Q_y)
=
S(q_x,Q_y){\otimes}S_0
+W(Q_y){\otimes}S_x
+G(q_x){\otimes}S_z,
\label{eq:electronic_hamiltonian}
\end{equation}
with
\begin{equation}
S(q_x,Q_y)
=\Delta
-{F_0q_x}
+\frac{\mu{\omega}_x^2q_x^2}{2}
+\frac{M\omega_y^2Q_y^2}{2}.
\label{eq:scalar_potential}
\end{equation}

\begin{equation}
W(Q_y)=G_0Q_y.
\label{eq:transverse_coupling}
\end{equation}

\begin{equation}
G(q_x)=-{F_0q_x},
\label{eq:longitudinal_coupling}
\end{equation}
Here, \(\Delta\) is the laser detuning, while \(\omega_x\) and \(\omega_y\) denote the vibrational frequencies of the relative (breathing) mode and the center-of-mass mode, respectively. The parameter \(F_0\) characterizes the spatial gradient of the Rydberg--Rydberg interaction \cite{PhysRevLett.92.207901,PhysRevA.72.063407}. The laser-induced coupling constant is \(G_0=\frac{k\Omega}{2\sqrt{2}}\), where \(k\) and \(\Omega\) are the wave number and Rabi frequency of the standing-wave laser field, respectively \cite{Leibfried_2003_2,Monroe_2021,Cai_2021_NJP}. We note that the definitions of \(F_0\) and \(G_0\) used here differ from those in Ref.~\cite{belfakir2026exploring} by numerical factors, which have been absorbed into the coupling constants for notational simplicity. Further details can be found in Ref.~\cite{belfakir2026exploring}. 

The two coordinate-dependent couplings \(G(q_x){\otimes}S_z\) and \(W(Q_y){\otimes}S_x\) involve different electronic operators and generate the CI. The term \(-F_0q_x{\otimes}S_0\), contained in the scalar potential \(S(q_x,Q_y)\), tilts both adiabatic surfaces equally along \(q_x\) and produces the sloped geometry. The symmetric peaked CI is recovered by removing this state-independent linear term while retaining \(G(q_x){\otimes}S_z\). A complete derivation of the effective Hamiltonian and its range of validity can be found in Ref.~\cite{belfakir2026exploring}.
\subsection{Potential Energy Surfaces and the CI}

Following the Born--Huang approach~\cite{baer2003general,born1996dynamical}, the nuclear
motion is governed by the adiabatic potential energy surfaces, obtained as the
eigenvalues of the electronic Hamiltonian $H_\mathrm{ele}$ at fixed phonon displacements
$(q_x, Q_y)$.  From Eq. (\ref{eq:electronic_hamiltonian}), the adiabatic PES are
\begin{equation}
    E_{\pm}(q_x, Q_y)
    = S(q_x, Q_y)
    \pm \sqrt{G(q_x)^2 + W(Q_y)^2}.
\end{equation}
A CI occurs where $E_+ = E_-$, requiring simultaneously $G(q_x) = 0$
and $W(Q_y) = 0$, which gives the CI position $(q_x^*, Q_y^*) = (0, 0)$. The presence of the linear term \(-F_0q_x\) in the scalar potential \(S(q_x,Q_y)\) tilts both adiabatic potential-energy surfaces equally along the \(q_x\) direction, giving rise to a sloped CI. When this term is removed while the coupling \(G(q_x)\otimes{S_z}\) is retained, the symmetric peaked CI is recovered. The  distinction between the sloped
and peaked CI geometries is illustrated in
Fig.~\ref{fig:physical_setup}. Panels~(b) and (c) show cuts through the adiabatic
potential-energy surfaces along \(q_x\) at \(Q_y=0\). The sloped
geometry is asymmetric because of the state-independent linear force,
whereas removing this term produces the symmetric peaked CI.

\subsection{Quantized Spin--Phonon Hamiltonian}

Having characterized the CI in coordinate space, we now introduce a quantized description of the two vibrational modes \cite{ChaudharyNathLi2024}. This representation is more convenient for studying the coherent and dissipative dynamics because it allows us to follow the phonon populations in each mode and their coupling to the electronic states \cite{ChaudharyNathLi2024}.

{We describe the breathing motion along $x$
and the center-of-mass motion along $y$ using the harmonic
normal modes derived in Ref.~\cite{belfakir2026exploring}.
This description applies to small oscillations around
equilibrium, where the motional extent, typically a few tens
of nanometres, is much smaller than the micrometre-scale
ion separation. Within this approximation, the free
vibrational Hamiltonian separates into two independent
harmonic oscillators.} We therefore introduce the annihilation and creation operators
$a_x$, $a_x^\dagger$ for the breathing mode and
$a_y$, $a_y^\dagger$ for the center-of-mass mode.
The corresponding zero-point fluctuation amplitudes
are defined as
\begin{equation}
q_{0}
=
\sqrt{\frac{\hbar}{2\mu\omega_x}},
\label{eq:q_zpf}
\end{equation}
and
\begin{equation}
Q_{0}
=
\sqrt{\frac{\hbar}{2M\omega_y}}.
\label{eq:Q_zpf}
\end{equation}

The vibrational coordinates can then be written as
\begin{equation}
q_x
=
q_{0}
\left(a_x+a_x^\dagger\right),
\label{eq:quantized_qx}
\end{equation}
and
\begin{equation}
Q_y
=
Q_{0}
\left(a_y+a_y^\dagger\right).
\label{eq:quantized_Qy}
\end{equation}

Here, \(a_x\) (\(a_x^\dagger\)) annihilates (creates) one phonon
in the breathing mode, while \(a_y\) (\(a_y^\dagger\)) annihilates
(creates) one phonon in the center-of-mass mode. Substituting these expressions into the coordinate-space Hamiltonian gives
\begin{widetext}
\begin{equation}
H=
\left[\Delta+
\hbar\omega_x\left(a_x^\dagger a_x+\frac{1}{2}\right)
+
\hbar\omega_y\left(a_y^\dagger a_y+\frac{1}{2}\right) 
\right]{\otimes}S_0-g_x\left(a_x+a_x^\dagger\right)\otimes{S_0}
-g_x\left(a_x+a_x^\dagger\right){\otimes}S_z
+g_y\left(a_y+a_y^\dagger\right){\otimes}S_x
\label{eq:quantized_hamiltonian_0}
\end{equation}
\end{widetext}
where the effective coupling strengths are
\begin{equation}
g_x={F_0}
\sqrt{\frac{\hbar}{2\mu\omega_x}},
\label{eq:gx}
\end{equation}
and
\begin{equation}
g_y=G_0\sqrt{\frac{\hbar}{2M\omega_y}}.
\label{eq:gy}
\end{equation}

The first line of Eq.~\eqref{eq:quantized_hamiltonian_0} describes the free vibrational motion. The second term proportional to \(S_0\) is the state-independent displacement responsible for tilting the CI, whereas the terms proportional to \(S_z\) and \(S_x\) couple the two vibrational modes to different electronic operators. The detuning \(\Delta\) produces a common energy shift within the effective electronic subspace and therefore does not affect the geometry of the CI. We consequently set \(\Delta=0\) throughout. Similarly, the vibrational zero-point energies contribute only a constant energy shift and are omitted. After setting \(\Delta=0\) and omitting the zero-point energies, the
Hamiltonian within the CI subspace becomes
\begin{widetext}
\begin{equation}
H=
\left(
\hbar\omega_{x}a_x^\dagger a_x
+
\hbar\omega_{y}a_y^\dagger a_y
\right){\otimes}S_0-g_x\left(a_x+a_x^\dagger\right)\otimes{S_0}
-g_x\left(a_x+a_x^\dagger\right){\otimes}S_z
+g_y\left(a_y+a_y^\dagger\right){\otimes}S_x
\label{eq:quantized_hamiltonian}
\end{equation}
\end{widetext}

Equation~\eqref{eq:quantized_hamiltonian} provides the starting point
for the coherent calculation. Its extension to the complete
electronic Hilbert space, required for the dissipative dynamics, is
introduced below.
\subsection{Schrödinger Equation}
The relevant Rydberg states have lifetimes on the order of several microseconds or longer, while typical trapping frequencies and spin--phonon coupling strengths lie in the MHz range \cite{gambetta2021exploring,belfakir2026exploring}. These energy scales give rise to electronic and vibrational dynamics on microsecond timescales, compatible with current ion-trap technologies. Consequently, at sufficiently short times, the dynamics can be studied coherently before spontaneous emission becomes significant. In this regime, the electronic--vibrational system is well described by the Schrödinger equation

\begin{equation}
i\hbar\frac{\partial}{\partial t}\ket{\psi(t)}=H\ket{\psi(t)},
\label{eq:schrodinger}
\end{equation}
 where \(H\) is the quantized spin--phonon Hamiltonian given in Eq.~\eqref{eq:quantized_hamiltonian}.  For the coherent dynamics, the initial electronic state belongs to
the CI subspace spanned by \(\{\ket{+},\ket{rr}\}\), and the
Hamiltonian does not couple this subspace to its orthogonal
complement. The evolution therefore remains restricted dynamically
to the CI subspace. Hence, Eq.~\eqref{eq:schrodinger} can be solved numerically in the truncated electronic--vibrational basis
\begin{equation}
\{\ket{n_x}\}_{n_x=0}^{N_x-1}
\otimes
\{\ket{n_y}\}_{n_y=0}^{N_y-1}\otimes \{
\ket{+},\ket{rr}
\}
\label{eq:truncated_basis}
\end{equation}
where \(N_x\) and \(N_y\) denote the Fock-space truncation limits for the breathing and center-of-mass modes, respectively.

The expectation value of an observable \(\mathcal{O}\) is calculated as
\begin{equation}
\langle\mathcal{O}(t)\rangle=\bra{\psi(t)}\mathcal{O}\ket{\psi(t)}.
\label{eq:observable_expectation}
\end{equation}

\subsection{Lindblad Master Equation}
\label{sec:lindblad}
For evolution times comparable to or longer than the lifetime of the
Rydberg state, spontaneous emission can no longer be neglected. The
electronic--vibrational system must therefore be treated as an open
quantum system, whose state is described by the density operator
\(\rho(t)\) \cite{scully1997quantum,breuer2007theory}. Because spontaneous emission transfers electronic population outside
the CI subspace, we extend the description to the complete two-ion
electronic Hilbert space. For the dissipative calculation, we
therefore use the electronic basis
\begin{equation}
\left\{
\ket{gg},\ket{gr},\ket{rg},\ket{rr}
\right\},
\end{equation}
together with the truncated Fock spaces of the two vibrational modes.
The Hamiltonian governing the open-system dynamics is then
\begin{align}
H_{\mathrm{open}}={}&
\left(
\hbar\omega_x a_x^\dagger a_x
+
\hbar\omega_y a_y^\dagger a_y
\right)\otimes I_{\mathrm{el}}
\nonumber\\
&-g_x\left(a_x+a_x^\dagger\right)\otimes S_0
-g_x\left(a_x+a_x^\dagger\right)\otimes S_z
\nonumber\\
&+g_y\left(a_y+a_y^\dagger\right)\otimes S_x ,
\label{eq:open_hamiltonian}
\end{align}
Here, \(I_{\mathrm{el}}\) is the identity operator on the complete
two-ion electronic Hilbert space. The operators \(S_0\), \(S_x\), and
\(S_z\), previously defined within the CI subspace
\(\{\ket{+},\ket{rr}\}\), are now understood as their natural
extensions to the complete electronic Hilbert space: they retain
their action within the CI subspace and act as zero on its orthogonal
complement.

The free vibrational Hamiltonian originates from the confinement of
the ions in the Paul trap and therefore remains active for every
electronic state, including after spontaneous emission transfers the
population to \(\ket{gg}\). It is consequently proportional to
\(I_{\mathrm{el}}\). The terms proportional to \(S_0\) and \(S_z\)
originate from the spatial dependence of the Rydberg--Rydberg
interaction, whereas the term proportional to \(S_x\) arises from the
spatial dependence of the standing-wave laser coupling \cite{belfakir2026exploring}. These
interaction terms have support only within the CI subspace. Hence,
after the population reaches \(\ket{gg}\), they vanish, while the
vibrational modes continue to evolve under their free Hamiltonian.

Assuming Markovian dynamics and independent spontaneous emission from
the two ions, the time evolution is governed by the Lindblad master
equation
\begin{equation}
\frac{d\rho}{dt}
=
-\frac{i}{\hbar}
[H_{\mathrm{open}},\rho]
+
\sum_{j=1}^{2}\mathcal{D}[L_j]\rho .
\label{eq:master_equation}
\end{equation}

The first term in Eq.~\eqref{eq:master_equation} describes the coherent evolution generated by \(H_{\mathrm{open}}\), while the second term accounts for spontaneous emission \cite{chen2016dissipative,gelman2005dissipative,
burghardt2006excited,cederbaum2005short,saffman2010quantum}. For a collapse operator \(L_j\), the Lindblad dissipator is defined as
\begin{equation}
\mathcal{D}[L_j]\rho=L_j\rho L_j^\dagger
-\frac{1}{2}
\{
L_j^\dagger L_j,\rho
\}.
\label{eq:dissipator}
\end{equation}

We assume that each ion decays independently from the Rydberg state \(\ket{r}\) to the ground state \(\ket{g}\) with spontaneous-emission rate \(\gamma\).
The collapse operator associated with spontaneous emission
from the first ion is
\begin{equation}
L_1
=
\sqrt{\gamma}\,
I_{\mathrm{ph}}
\otimes
\left(\ket{g}\bra{r}\right)_1
\otimes I_2 .
\label{eq:collapse_operator_1}
\end{equation}

Similarly, spontaneous emission from the second ion is described by
\begin{equation}
L_2
=
\sqrt{\gamma}\,
I_{\mathrm{ph}}
\otimes I_1
\otimes
\left(\ket{g}\bra{r}\right)_2 .
\label{eq:collapse_operator_2}
\end{equation}
Here, \(I_1\) and \(I_2\) are the identity operators acting on the internal states of the first and second ions, respectively, while \(I_{\mathrm{ph}}\) is the identity operator acting on the two vibrational modes. 

The collapse operators act directly on the electronic degrees of freedom and do not create or annihilate phonons. Nevertheless, because the electronic and vibrational degrees of freedom are coupled through \(H_{\mathrm{open}}\), spontaneous emission can indirectly influence the vibrational dynamics. In the limit \(\gamma=0\), Eq.~\eqref{eq:master_equation} reduces to the coherent von Neumann equation.

In the present model, each ion contains a single Rydberg state \(\ket{r}\), and spontaneous emission is described by the transition \(\ket{r}\rightarrow\ket{g}\). This differs from the scheme considered in Ref.~\cite{ChaudharyNathLi2024}, where two distinct Rydberg states, \(\ket{r_1}\) and \(\ket{r_2}\), can independently decay to the ground state. The two approaches therefore involve different electronic level structures and different dissipative channels. The minimal two-level description adopted here reduces the number of electronic degrees of freedom and allows us to focus directly on how spontaneous emission affects the vibronic dynamics near the sloped CI.

{Following the effective treatment of electronic
relaxation in Ref.~\cite{ChaudharyNathLi2024}, we focus on
spontaneous emission and neglect additional motional noise
and photon recoil. The resulting dynamics should therefore
be understood within this idealized limit.}

The expectation value of an observable \(\mathcal{O}\) at time \(t\)
is obtained from the density operator as
\begin{equation}
\langle\mathcal{O}(t)\rangle
=
\operatorname{Tr}
\left[
\rho(t)\mathcal{O}
\right],
\label{eq:open_expectation_value}
\end{equation}
where the trace is taken over the complete electronic--vibrational
Hilbert space.

\section{Vibronic Dynamics near the Sloped CI}
\label{sec:dynamics}

In this section, we investigate the coupled electronic and
vibrational dynamics in the vicinity of the CI. For
concreteness, we consider trapped \(^{88}\mathrm{Sr}^{+}\) Rydberg
ions and adopt experimentally relevant parameters ~\cite{gambetta2021exploring,
belfakir2026exploring}. However, the
theoretical framework is not restricted to this particular ionic
species and can be extended to other trapped Rydberg ions through
appropriate choices of electronic states, vibrational frequencies,
and spin--phonon coupling strengths.

We first analyze the coherent dynamics on timescales much shorter than
the Rydberg-state lifetime and subsequently examine how spontaneous
emission modifies the electronic and vibrational dynamics.    The parameters used in the numerical calculations are provided in the
caption of Fig.~\ref{fig:collective_spin}. These values are compatible
with current ion-trap technologies, and moderate variations within the
same parameter regime do not qualitatively alter the reported
dynamics. The coherent and dissipative dynamics were calculated
numerically using the Quantum Toolbox in Python
(QuTiP)~\cite{johansson2012qutip,johansson2013qutip}, and convergence
with respect to the vibrational Fock-space truncation was verified.

\subsection{Coherent Dynamics}
\label{sec:coherent_dynamics}

We first consider the dynamics in the absence of spontaneous
emission. For evolution times much shorter than the lifetime of the
Rydberg state, dissipative effects can be neglected, and the system
evolves unitarily according to the Schrödinger equation (\ref{eq:schrodinger}).
The system is initialized in the separable electronic--vibrational
state
\begin{equation}
\ket{\psi(0)}
=
\ket{\alpha_x=1,\alpha_y=0}\otimes\ket{+}.
\label{eq:initial_state_dynamics}
\end{equation}
Here,
\(\ket{\alpha_x,\alpha_y}
=\ket{\alpha_x}\otimes\ket{\alpha_y}\)
is a product of coherent states of the two vibrational modes. For
\(\mu=x,y\), each coherent state is expanded in the corresponding
Fock basis as
\begin{equation}
\ket{\alpha_\mu}
=
e^{-|\alpha_\mu|^2/2}
\sum_{n_\mu=0}^{\infty}
\frac{\alpha_\mu^{n_\mu}}
{\sqrt{n_\mu!}}
\ket{n_\mu}.
\label{eq:coherent_state}
\end{equation}
Thus, the breathing mode is initially prepared in a coherent state
displaced along the \(q_x\) direction, whereas the center-of-mass mode
is initially in its vacuum state. The electronic component is
prepared in the symmetric single-excitation state \(\ket{+}\).

The time-dependent expectation values of the breathing-mode
displacement and the phonon populations  are evaluated using
Eq.~\eqref{eq:observable_expectation}. The electronic populations are
calculated from the corresponding projectors as
\begin{equation}
n_s(t)
=
\bra{\psi(t)}
\left(
I_{\mathrm{ph}}\otimes\ket{s}\bra{s}
\right)
\ket{\psi(t)},
\qquad
s\in\{+,rr,gg\}.
\label{eq:electronic_populations_coherent}
\end{equation}

\begin{figure*}
    \centering
    \includegraphics[width=\textwidth]
    {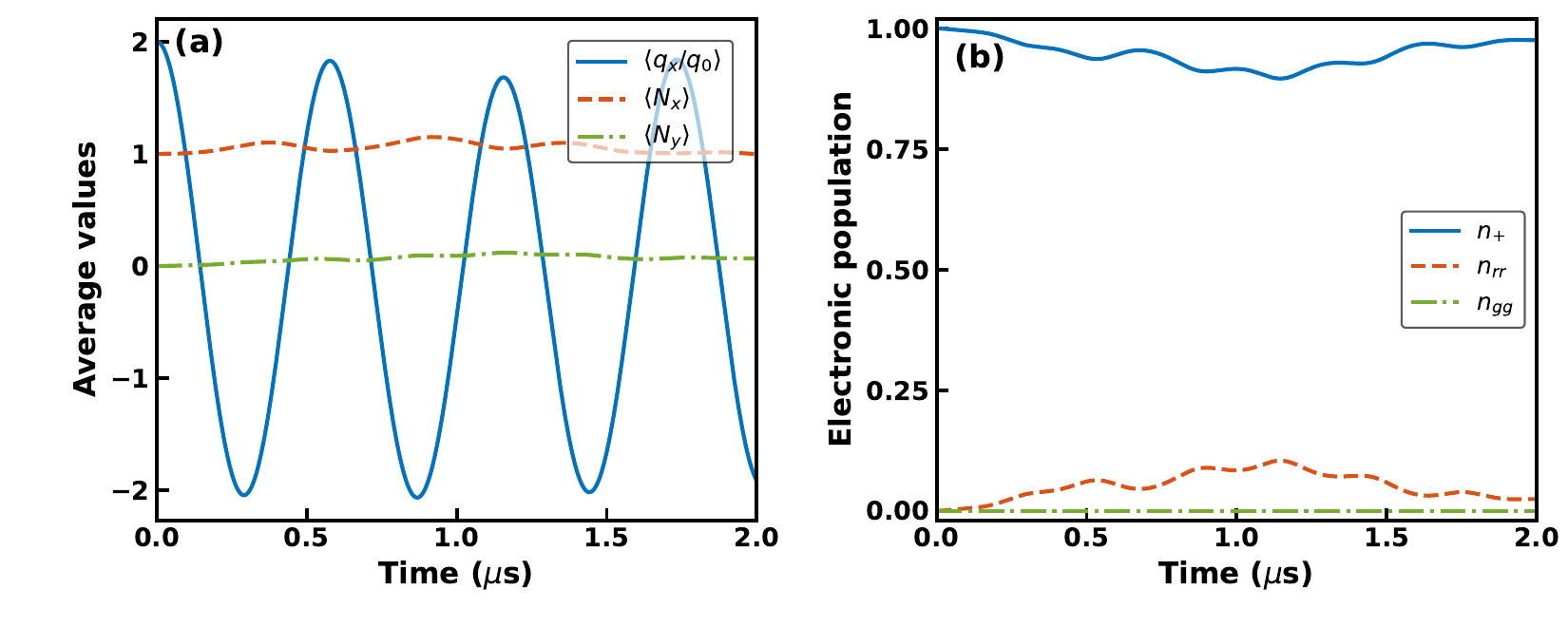}
\caption{
Coherent electronic--vibrational dynamics near the sloped CI.
(a) Time evolution of the dimensionless mean breathing-mode
displacement \(\langle q_x/q_0\rangle\) and the mean phonon
populations \(\langle N_x\rangle\) and \(\langle N_y\rangle\).
(b) Electronic populations \(n_{+}\), \(n_{rr}\), and \(n_{gg}\).
The system is initialized in
\(\ket{\psi(0)}
=\ket{\alpha_x=1,\alpha_y=0}\otimes\ket{+}\), and spontaneous
emission is neglected. The calculations are performed for
\(^{88}\mathrm{Sr}^{+}\) ions with $m = 87.9 \times 1.66 \times 10^{-27}\,\mathrm{kg}$,
\(\omega_x/(2\pi)=1.7320~\mathrm{MHz}\),
\(\omega_y/(2\pi)=1.6000~\mathrm{MHz}\),
\(g_x/(2\pi\hbar)=-0.9349~\mathrm{MHz}\), and
\(g_y/(2\pi\hbar)=0.1619~\mathrm{MHz}\).
The characteristic breathing-mode position scale is
\(q_0=8.1477~\mathrm{nm}\).
}
    \label{fig:collective_spin}
\end{figure*}

Figure~\ref{fig:collective_spin} shows the coherent vibronic dynamics
near the sloped CI, together with the corresponding electronic
populations. The mean breathing-mode coordinate
\(\langle q_x/q_0\rangle\) undergoes nearly periodic oscillations,
describing the coherent motion of the initially displaced
vibrational wave packet. The corresponding phonon population
\(\langle N_x\rangle\) remains close to its initial value, with small
modulations arising from the coupling between the electronic and
vibrational degrees of freedom.

The transverse phonon population \(\langle N_y\rangle\) remains close
to zero throughout the simulated interval, showing that the
transverse mode remains only weakly excited for the chosen initial
state and parameters.

Initially, \(n_{+}(0)=1\), while
\(n_{rr}(0)=n_{gg}(0)=0\). During the evolution, a small fraction of
the population is coherently transferred from \(\ket{+}\) to
\(\ket{rr}\). This transfer is generated by the transverse
spin--phonon coupling
\(g_y(a_y+a_y^\dagger)S_x\), which couples the two electronic states.
For the chosen parameters, however, the transfer remains weak, and
the accompanying transverse-mode population
\(\langle N_y\rangle\) stays close to zero over the simulated
interval.
\begin{figure*}
    \centering
    \includegraphics[width=\textwidth]{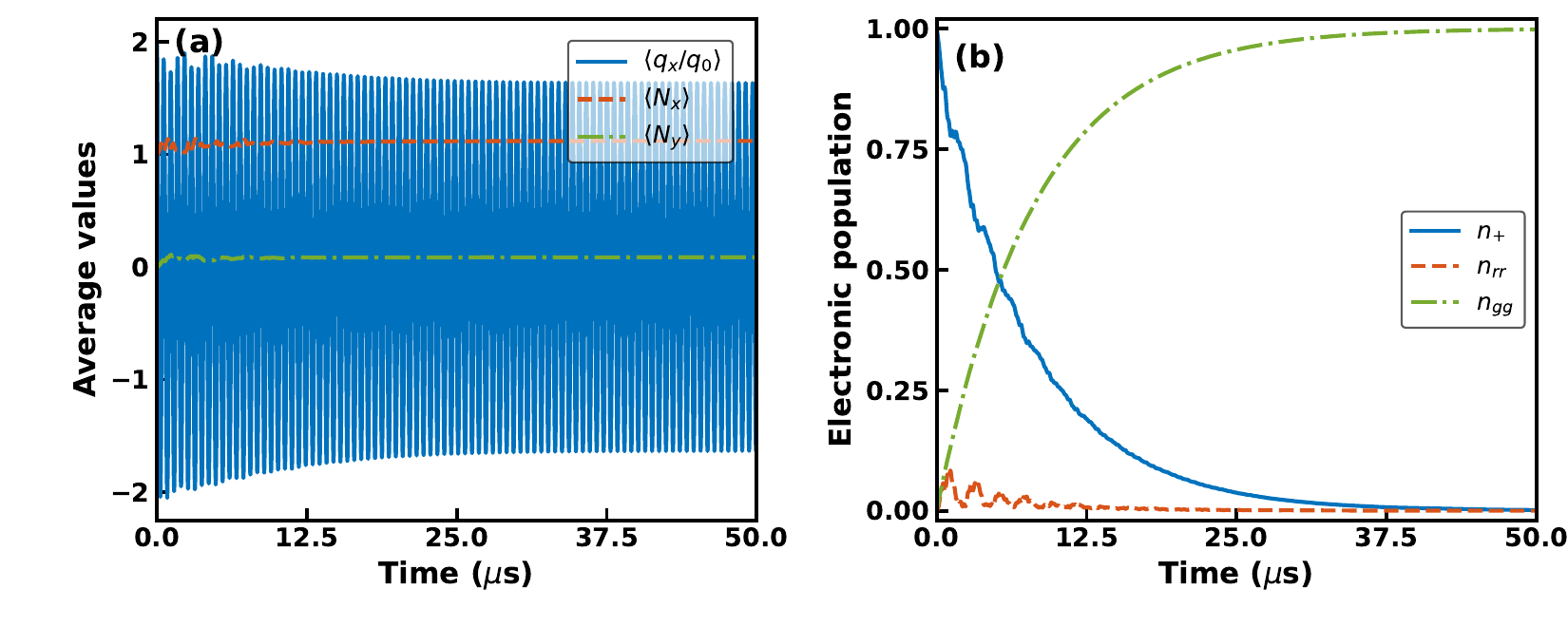}
    \caption{
    Dissipative electronic--vibrational dynamics near the sloped CI.
    (a) Time evolution of the dimensionless breathing-mode displacement
    \(\langle q_x/q_0\rangle\) and the mean phonon populations
    \(\langle N_x\rangle\) and \(\langle N_y\rangle\).
    (b) Corresponding electronic populations \(n_{+}\), \(n_{rr}\),
    and \(n_{gg}\). The initial state and Hamiltonian parameters are
    the same as in Fig.~\ref{fig:collective_spin}. We take the spontaneous-emission rate to be
$\gamma=0.13\,\mu\mathrm{s}^{-1}$, following the value used
for Sr$^+$ $50S$-state relaxation in
Ref.~\cite{ChaudharyNathLi2024}.}
    \label{fig:dissipative_sloped_dynamics}
\end{figure*}
Because spontaneous emission is absent, no population is transferred
to the electronic ground state, and \(n_{gg}(t)=0\) throughout the
evolution. The coherent dynamics therefore remain confined to the CI
subspace, so that
\begin{equation}
n_{+}(t)+n_{rr}(t)=1.
\label{eq:coherent_population_conservation}
\end{equation}

\subsection{Dissipative Dynamics}
\label{sec:dissipative_dynamics}

We now consider the dynamics in the presence of spontaneous emission.
On timescales comparable to the lifetime of the Rydberg state,
radiative decay can no longer be neglected, and the
electronic--vibrational system must be treated as an open quantum
system \cite{chen2016dissipative,gelman2005dissipative,
burghardt2006excited,cederbaum2005short,saffman2010quantum}. Its evolution is governed by the Lindblad master equation
given in Eq.~\eqref{eq:master_equation}, with the initial density
operator
\begin{equation}
\rho(0)
=
\ket{\psi(0)}\bra{\psi(0)},
\label{eq:initial_density_operator}
\end{equation}
where \(\ket{\psi(0)}\) is defined in
Eq.~\eqref{eq:initial_state_dynamics}. We take the spontaneous-emission
rate to be
\(\gamma=0.13~\mu\mathrm{s}^{-1}\). 

The time-dependent expectation values of the breathing-mode
displacement and the phonon populations are evaluated using the trace
formula in Eq.~\eqref{eq:open_expectation_value}. The electronic
populations are calculated from the corresponding projectors as
\begin{equation}
n_s(t)
=
\operatorname{Tr}\!\left[
\rho(t)
\left(
I_{\mathrm{ph}}\otimes\ket{s}\bra{s}
\right)
\right],
\qquad
s\in\{+,rr,gg\}.
\label{eq:electronic_populations_open}
\end{equation}

Figure~\ref{fig:dissipative_sloped_dynamics} shows the influence of
spontaneous emission on the coupled electronic and vibrational
dynamics. As shown in Fig.~\ref{fig:dissipative_sloped_dynamics}(b),
the population of the initially prepared state \(\ket{+}\) decreases
on the timescale set by \(\gamma^{-1}\). A small transient population
develops in \(\ket{rr}\) as a result of the coherent transverse
spin--phonon coupling. At longer times, spontaneous emission
irreversibly transfers the electronic population to the ground state
\(\ket{gg}\), for which \(n_{gg}(t)\) approaches unity.

The vibrational response is shown in
Fig.~\ref{fig:dissipative_sloped_dynamics}(a). The breathing
coordinate continues to oscillate after the electronic population
has predominantly relaxed to \(\ket{gg}\). During the electronic
relaxation, the amplitude of the averaged motion is slightly reduced
because spontaneous-emission events occurring at different times
generate an incoherent mixture of vibrational states. Once the
population reaches \(\ket{gg}\), the spin--phonon couplings no longer
act, but the previously generated vibrational state continues to
evolve under the free phonon Hamiltonian.

The mean breathing-mode population \(\langle N_x\rangle\) remains
close to its initial value throughout the evolution. By contrast,
only a weak excitation is generated in the initially unoccupied
transverse mode, as indicated by the small but finite value of
\(\langle N_y\rangle\). Thus, the fully sloped geometry does not
produce a substantial transfer of excitation into the transverse
mode for the present initial state and parameters.

\section{Influence of the CI Geometry}
\label{sec:geometry}
In the preceding section, we characterized the coherent and dissipative vibronic dynamics near the sloped CI. We now investigate to what extent the observed behavior is determined by the geometry of the intersection. To isolate this effect, we first compare the sloped CI with the symmetric peaked geometry obtained by removing the state-independent force while keeping the initial state, spin--phonon couplings, vibrational frequencies, and spontaneous-emission rate unchanged. We then continuously vary the strength of the slope term to determine how the electronic and vibrational dynamics evolve between the two limiting geometries. This analysis reveals whether the slope produces a gradual modification of the dynamics or gives rise to an enhanced response at an intermediate geometry.
\subsection{Dissipative Dynamics near the Peaked CI}
\label{sec:peaked_ci_dynamics}
As a reference geometry, we consider the symmetric peaked conical
intersection obtained by removing the state-independent term
\begin{equation}
-g_x\left(a_x+a_x^\dagger\right){\otimes}S_0
\end{equation}
from the Hamiltonian while retaining the state-dependent coupling
\begin{equation}
-g_x\left(a_x+a_x^\dagger\right){\otimes}S_z.
\end{equation}
The initial state, Hamiltonian parameters, spontaneous-emission rate,
and numerical truncation are identical to those used for the sloped
CI. The differences between the two cases can therefore be attributed
to the absence of the state-independent force responsible for tilting
the CI.

\begin{figure*}
    \centering
    \includegraphics[width=\textwidth]{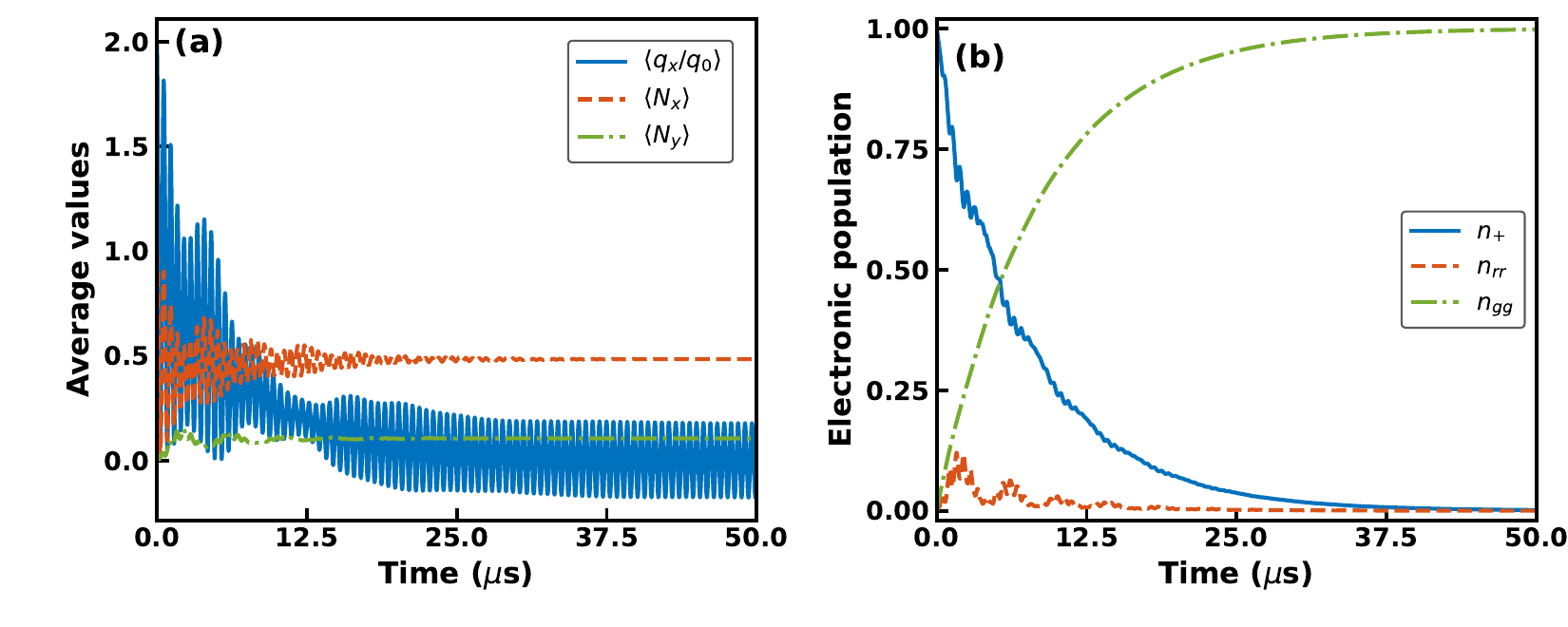}
    \caption{
    Dissipative electronic--vibrational dynamics near the peaked CI.
    (a) Time evolution of the dimensionless breathing-mode displacement
    \(\langle q_x/q_0\rangle\) and the mean phonon populations
    \(\langle N_x\rangle\) and \(\langle N_y\rangle\).
    (b) Corresponding electronic populations \(n_{+}\), \(n_{rr}\),
    and \(n_{gg}\). The initial state and all physical parameters,
    including the spontaneous-emission rate
    \(\gamma=0.13~\mu\mathrm{s}^{-1}\), are the same as those used for
    the sloped CI in Fig.~\ref{fig:dissipative_sloped_dynamics}.
    }
    \label{fig:dissipative_peaked_dynamics}
\end{figure*}

Figure~\ref{fig:dissipative_peaked_dynamics}(a) shows that the
breathing-mode dynamics near the peaked CI differ markedly from those
obtained for the sloped geometry. The oscillations of
\(\langle q_x/q_0\rangle\) exhibit a rapid reduction in amplitude,
and the mean displacement approaches the vicinity of the origin at
long times. Nevertheless, the mean phonon population
\(\langle N_x\rangle\) remains finite. The reduction of the mean
displacement therefore does not correspond to vibrational cooling.
Instead, it reflects a loss of coherent displacement arising from the
coupled spin--phonon dynamics and the incoherent mixing induced by
spontaneous emission.

The different breathing-mode response can be related to the force
acting on the initially prepared electronic state. For the sloped CI,
the state-independent and state-dependent contributions cancel at
\(t=0\), because \((S_0+S_z)\ket{+}=0\). This cancellation is not
generally maintained during the subsequent evolution, since the
transverse coupling generates a finite \(\ket{rr}\) component, for
which \((S_0+S_z)\ket{rr}=2\ket{rr}\). In the peaked geometry, the
\(S_0\) term is absent, and the initial state is immediately subjected
to the \(S_z\)-dependent force. Consequently, the two geometries
produce different evolutions of the breathing-mode wave packet and
its mean coherent displacement. A small but persistent
population also develops in the transverse mode, as indicated by
\(\langle N_y\rangle\).

The electronic populations are shown in
Fig.~\ref{fig:dissipative_peaked_dynamics}(b). As in the sloped
geometry, \(n_{+}(t)\) decreases on the timescale set by
\(\gamma^{-1}\), a small transient population develops in
\(\ket{rr}\), and \(n_{gg}(t)\) approaches unity at long times.
The electronic relaxation is therefore qualitatively similar for the
two CI geometries and is predominantly governed by the
spontaneous-emission rate. In contrast, their vibrational responses
are substantially different. These results demonstrate that the
geometry of the CI is primarily encoded in the
residual phonon dynamics, even after the electronic excitation has
decayed.

\subsection{Continuous Variation of the CI Slope}
\label{sec:slope_dependence}
Having examined the peaked and fully sloped geometries separately, we
now investigate how the vibronic dynamics evolve continuously between
these two limits. To this end, we introduce a dimensionless parameter
\(\lambda\) that controls the strength of the state-independent force.
The Hamiltonian is written as
\begin{equation}
H(\lambda)
=
H_{\mathrm{open}}
+
(1-\lambda)g_x
\left(a_x+a_x^\dagger\right)\otimes S_0 .
\label{eq:lambda_hamiltonian}
\end{equation}
We emphasize that \(\lambda\) is introduced as a theoretical
interpolation parameter that isolates the influence of the
state-independent tilt while keeping the two branching-plane
couplings fixed. It therefore allows us to compare different CI
geometries under otherwise identical dynamical conditions. In the
microscopic model, the \(S_0\) and \(S_z\) terms originate from the
same spatial gradient of the Rydberg--Rydberg interaction; accordingly,
varying \(\lambda\) should not be interpreted as changing a single
microscopic interaction parameter.
The value \(\lambda=0\) corresponds to the peaked CI, whereas
\(\lambda=1\) recovers the fully sloped geometry. Intermediate values
continuously vary the state-independent force without modifying the
remaining spin--phonon couplings.

To characterize the vibrational response, we introduce the
time-averaged phonon populations
\begin{equation}
\overline{N}_{\mu}(\lambda)
=
\frac{1}{t_2-t_1}
\int_{t_1}^{t_2}
\langle N_\mu(t)\rangle\,dt,
\qquad
\mu=x,y,
\label{eq:time_averaged_phonon_population}
\end{equation}
where \([t_1,t_2]\) denotes the chosen observation interval. Unlike a
single final-time value, this quantity is less sensitive to the phase
of the remaining vibrational oscillations.
\subsubsection{Closed-system response}
\begin{figure*}
    \centering
    \includegraphics[width=\textwidth]
    {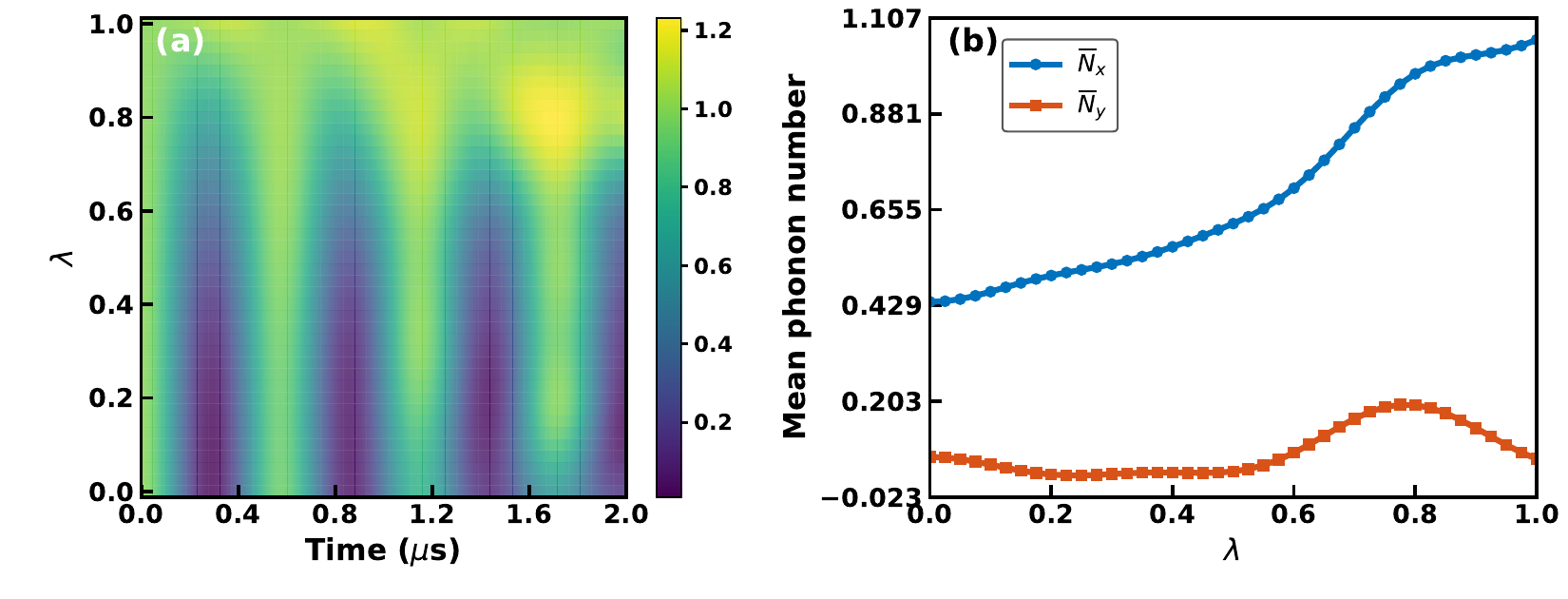}
    \caption{
    Dependence of the coherent vibrational dynamics on the
    CI geometry. (a) Breathing-mode phonon
    population \(\langle N_x(t)\rangle\) as a function of time and
    the slope parameter \(\lambda\). (b) Phonon populations
    \(\overline{N}_x\) and \(\overline{N}_y\), averaged over
    \(0\leq t\leq2~\mu\mathrm{s}\), as functions of \(\lambda\).
    The limits \(\lambda=0\) and \(\lambda=1\) correspond,
    respectively, to the peaked and fully sloped CIs. Spontaneous
    emission is neglected, \(\gamma=0\), and all remaining
    parameters are the same as in the preceding figures.
    }
    \label{fig:lambda_closed}
\end{figure*}

We first examine the closed-system dynamics.
For this coherent calculation, the average defined in
Eq.~\eqref{eq:time_averaged_phonon_population} is evaluated over the
simulated interval \(0\leq t\leq2~\mu\mathrm{s}\). The results are
shown in Fig.~\ref{fig:lambda_closed}. The heat map in
Fig.~\ref{fig:lambda_closed}(a) displays the coherent oscillations of
the breathing-mode population \(\langle N_x(t)\rangle\). Both their
amplitude and temporal structure vary continuously with \(\lambda\),
demonstrating that the state-independent force modifies the coherent
vibronic dynamics rather than producing only a static displacement of
the breathing mode.

As shown in Fig.~\ref{fig:lambda_closed}(b), the time-averaged
breathing-mode population \(\overline{N}_x\) generally increases with
the slope parameter and reaches its largest value in the fully
sloped limit, \(\lambda=1\). By contrast, the transverse-mode
population \(\overline{N}_y\) exhibits a pronounced nonmonotonic
dependence on the CI geometry, with a maximum near
\(\lambda\simeq0.8\). The intermediate-slope enhancement in the
closed system is therefore most clearly manifested in the initially
unoccupied transverse mode.

The peak in \(\overline{N}_y\) shows that excitation of the initially
unoccupied transverse mode is most efficient at an intermediate CI
slope rather than at either limiting geometry. Since the
state-independent force acts directly only on the breathing
coordinate, this transverse response results from its indirect
modification of the coupled electronic--vibrational evolution. At
intermediate slopes, the resulting dynamics favor transfer into the
\(y\) mode through the coupling
\(g_y(a_y+a_y^\dagger){\otimes}S_x\). Toward \(\lambda=1\), the
state-independent and state-dependent forces initially acting on
\(\ket{+}\) increasingly compensate one another, which is consistent
with the subsequent reduction of \(\overline{N}_y\).

The appearance of this maximum in the absence of spontaneous emission
shows that coherent vibronic dynamics are sufficient to generate the
geometry-dependent enhancement.
Dissipation may modify its magnitude, but it is not responsible for
creating the geometry-dependent enhancement.
\subsubsection{Eigenstate Mixing and Transverse-Mode Enhancement}
\label{sec:eigenstate_mixing}

To clarify the origin of the enhanced transverse-mode response at an
intermediate CI slope, we analyze the decomposition of the initial
state in the eigenbasis of the closed-system Hamiltonian. For each
value of \(\lambda\), the vibronic eigenstates
\(\ket{\phi_n(\lambda)}\) are defined by
\begin{equation}
H(\lambda)\ket{\phi_n(\lambda)}
=
E_n(\lambda)\ket{\phi_n(\lambda)}.
\label{eq:vibronic_eigenstates}
\end{equation}
The spectral weight of the initial state in the \(n\)th eigenstate is
\begin{equation}
p_n(\lambda)
=
\left|
\braket{\phi_n(\lambda)|\psi(0)}
\right|^2.
\label{eq:spectral_weight}
\end{equation}

We quantify the number of vibronic eigenstates contributing
appreciably to the initial state through the participation ratio
\begin{equation}
\mathcal{P}(\lambda)
=
\left[
\sum_n p_n^2(\lambda)
\right]^{-1}
=
\left[
\sum_n
\left|
\braket{\phi_n(\lambda)|\psi(0)}
\right|^4
\right]^{-1}.
\label{eq:participation_ratio}
\end{equation}
A small value of \(\mathcal{P}\) indicates that the initial state is
concentrated in a small number of eigenstates, whereas a larger value
signals enhanced multistate vibronic mixing.

\begin{figure}
    \centering
    \includegraphics[width=\columnwidth]
    {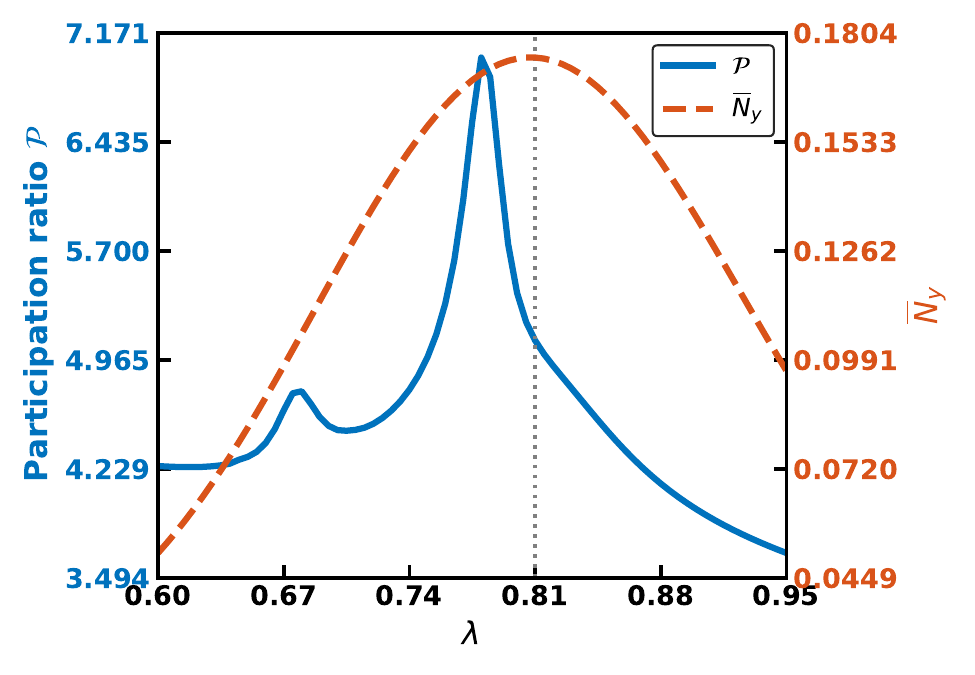}
    \caption{
    Participation ratio \(\mathcal{P}\) of the initial state (solid
    blue curve) and time-averaged transverse-mode population
    \(\overline{N}_y\) (dashed orange curve) as functions of the slope
    parameter \(\lambda\). The phonon population is averaged over
    \(0\leq t\leq2~\mu\mathrm{s}\), and spontaneous emission is
    neglected. The vertical dotted line marks the maximum of
    \(\overline{N}_y\). All parameters and the initial state are the
    same as those used in Fig.~\ref{fig:lambda_closed}.
    }
    \label{fig:participation_ratio}
\end{figure}

As shown in Fig.~\ref{fig:participation_ratio}, both the participation
ratio and the transverse phonon response exhibit pronounced maxima
in the intermediate-slope region near \(\lambda\simeq0.8\). Their
close correspondence supports the interpretation that the enhanced
transverse response is associated with increased multistate vibronic
mixing.

The maxima of \(\mathcal{P}\) and \(\overline{N}_y\) do not coincide
exactly because they characterize different properties.
The participation ratio depends only on the spectral decomposition
of the initial state, whereas \(\overline{N}_y\) is a finite-time
dynamical quantity that also depends on the energy differences,
phonon matrix elements, and coherent interference between the
populated eigenstates. Nevertheless, their close correspondence supports the interpretation
that enhanced vibronic eigenstate mixing underlies the
intermediate-slope transverse response.
\subsubsection{Open-system response}
\begin{figure*}
    \centering
    \includegraphics[width=\textwidth]
    {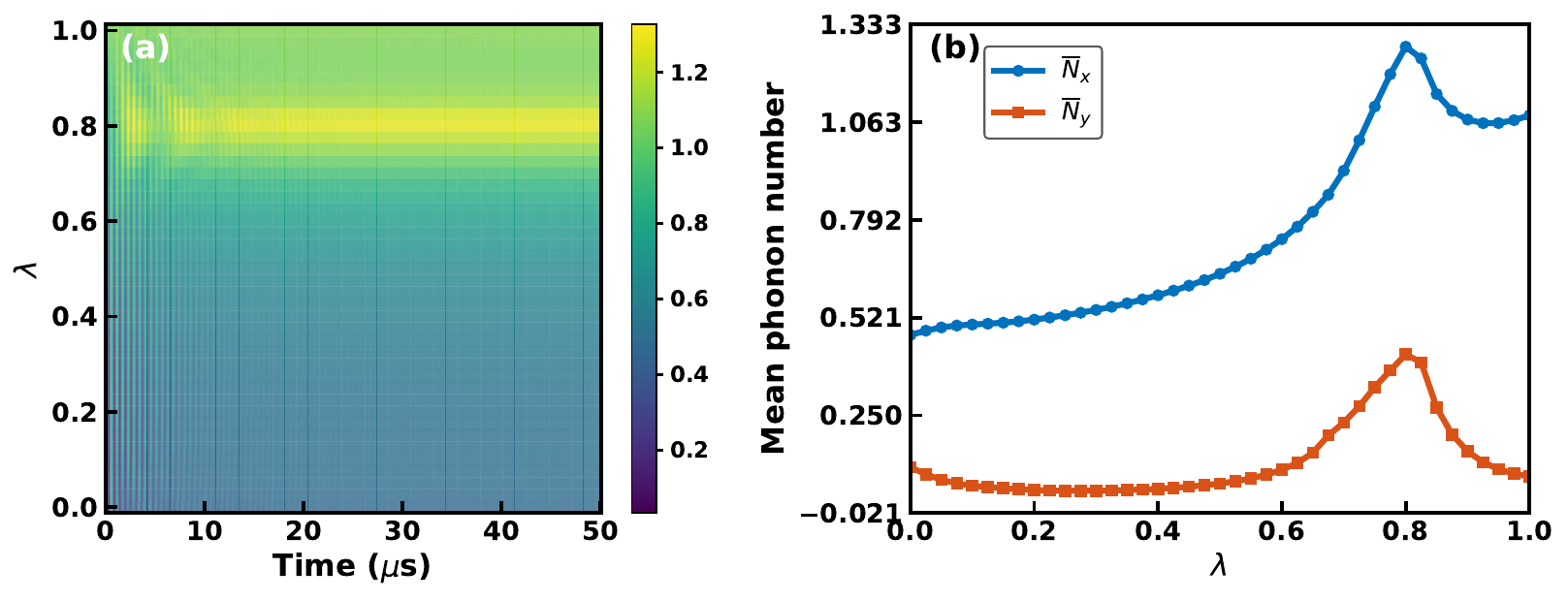}
    \caption{
    Dependence of the dissipative vibrational dynamics on the
    CI geometry. (a) Breathing-mode phonon
    population \(\langle N_x(t)\rangle\) as a function of time and
    the slope parameter \(\lambda\). (b) Residual phonon populations
    \(\overline{N}_x\) and \(\overline{N}_y\), averaged over
    \(30~\mu\mathrm{s}\leq t\leq50~\mu\mathrm{s}\), as functions
    of \(\lambda\). The spontaneous-emission rate is
    \(\gamma=0.13~\mu\mathrm{s}^{-1}\). The limits
    \(\lambda=0\) and \(\lambda=1\) correspond, respectively, to
    the peaked and fully sloped CIs. All remaining parameters are
    identical to those used in Fig.~\ref{fig:lambda_closed}.
    }
    \label{fig:lambda_open}
\end{figure*}

We next examine whether the geometry-dependent transverse response
survives in the presence of spontaneous emission.
Figure~\ref{fig:lambda_open} shows the corresponding results for
\(\gamma=0.13~\mu\mathrm{s}^{-1}\). In this case, the average defined
in Eq.~\eqref{eq:time_averaged_phonon_population} is evaluated over
\(30~\mu\mathrm{s}\leq t\leq50~\mu\mathrm{s}\), when the electronic
population has predominantly relaxed to \(\ket{gg}\).

The heat map in Fig.~\ref{fig:lambda_open}(a) reveals a particularly
strong breathing-mode response in a narrow region around
\(\lambda\simeq0.8\). The enhanced excitation is generated during
the electronic relaxation and remains visible at long times after
the population has predominantly reached \(\ket{gg}\).

As shown in Fig.~\ref{fig:lambda_open}(b), both residual phonon
populations depend nonmonotonically on the CI geometry. The
breathing-mode population \(\overline{N}_x\) increases with
\(\lambda\), develops a pronounced maximum near
\(\lambda\simeq0.8\), and then decreases toward the fully sloped
limit before exhibiting a weak recovery. The transverse population
\(\overline{N}_y\) initially decreases for weak slopes and then rises
sharply, reaching its maximum in approximately the same intermediate
region. It subsequently decreases as \(\lambda\) approaches unity.

The persistence of the transverse-mode maximum near the same geometry
as in the closed-system calculation shows that the feature is already
present in the coherent vibronic dynamics and is not created by
dissipation. Spontaneous
emission modifies the subsequent evolution and converts the
short-time excitation into a residual motional signature. The
pronounced maximum of \(\overline{N}_x\) in the open system further
shows that the phonon state left after electronic relaxation depends
sensitively on the CI geometry.

At long times, the spin--phonon interactions become inactive once the
electronic population has relaxed to \(\ket{gg}\). Because direct
vibrational damping is neglected, the phonon populations generated
before and during electronic relaxation remain stored in the two
motional modes. These residual populations therefore retain
information about the preceding vibronic dynamics even after the
electronic excitation has decayed.
\section{Robustness of the Geometry-Dependent Phonon Response}
\label{sec:robustness}

We now examine whether the intermediate-slope enhancement persists
under variations of the initial vibrational preparation and the
spontaneous-emission rate.
\subsection{Dependence on the Initial Vibrational State}
\label{sec:initial_state_dependence}

We first investigate whether the geometry-dependent phonon response
depends on the initial vibrational preparation. The electronic state
is kept fixed in \(\ket{+}\), while the breathing mode is prepared in
coherent states with different amplitudes. The initial state is
therefore
\begin{equation}
\ket{\psi_{\alpha_x}(0)}
=
\ket{\alpha_x,0}\otimes\ket{+},
\label{eq:initial_state_alpha}
\end{equation}
where \(\alpha_y=0\) and
\(\alpha_x=0.5,\,1.0,\) and \(1.5\). The corresponding initial mean
breathing-mode population is
\begin{equation}
\langle N_x(0)\rangle=|\alpha_x|^2,
\label{eq:initial_phonon_alpha}
\end{equation}
whereas the transverse mode is initially in the vacuum state,
\(\langle N_y(0)\rangle=0\). All Hamiltonian parameters and the
spontaneous-emission rate are kept unchanged.

\begin{figure*}
    \centering
    \includegraphics[width=\textwidth]{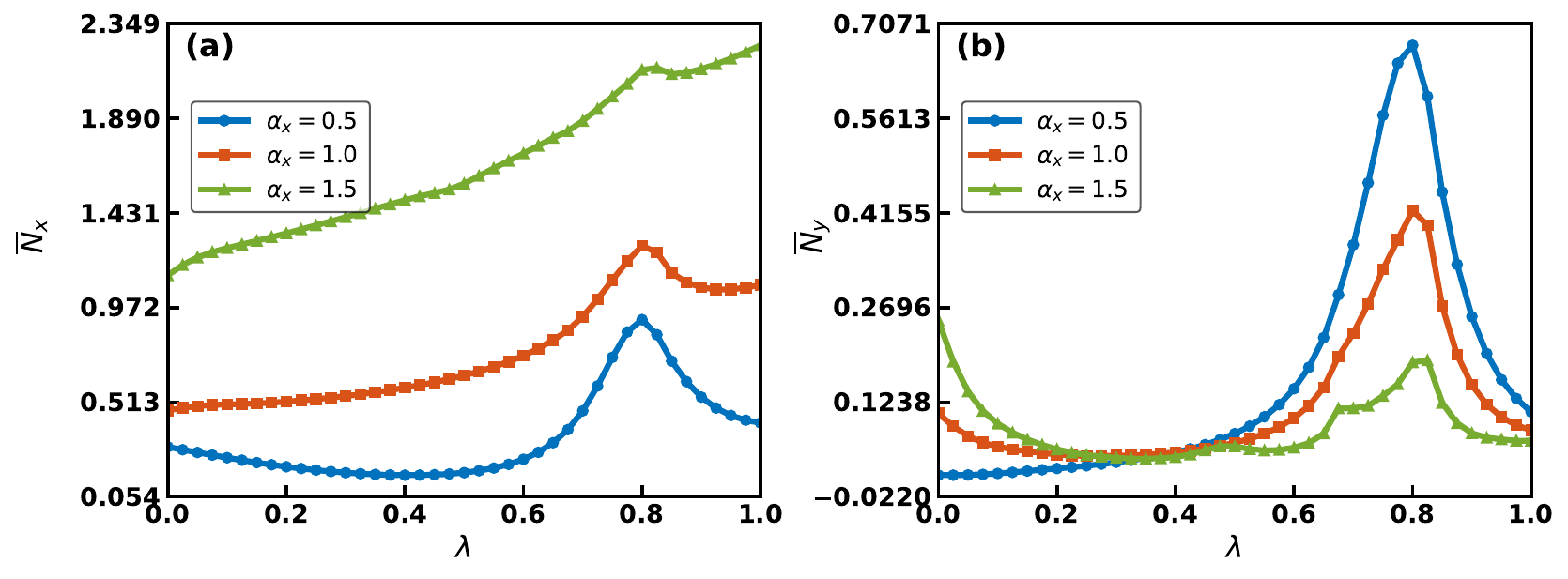}
    \caption{
    Dependence of the geometry-controlled phonon response on the
    initial coherent-state amplitude \(\alpha_x\).
    (a) Time-averaged breathing-mode population
    \(\overline{N}_x\) as a function of the slope parameter
    \(\lambda\).
    (b) Corresponding time-averaged transverse-mode population
    \(\overline{N}_y\).
    The results are shown for
    \(\alpha_x=0.5\), \(1.0\), and \(1.5\), with
    \(\alpha_y=0\). All remaining parameters, including
    \(\gamma=0.13~\mu\mathrm{s}^{-1}\), are identical to those used
    in Fig.~\ref{fig:lambda_open}.
    }
    \label{fig:alpha_dependence}
\end{figure*}

Figure~\ref{fig:alpha_dependence}(a) shows that the breathing-mode
response depends appreciably on the initial coherent-state amplitude.
For \(\alpha_x=0.5\), \(\overline{N}_x\) first decreases and then
develops a pronounced maximum near \(\lambda\simeq0.8\). A similar
maximum is obtained for \(\alpha_x=1\), although it appears on top of
a progressively increasing background. For the larger initial
amplitude \(\alpha_x=1.5\), the phonon population is dominated by the
initial breathing-mode excitation and increases almost monotonically
with \(\lambda\). In this case, the intermediate-slope feature
survives only as a shoulder or a change in slope near
\(\lambda\simeq0.8\). Thus, the maximum in
\(\overline{N}_x\) is sensitive to the initial vibrational energy.

A more robust geometry-dependent signature is found in the
transverse mode. As shown in Fig.~\ref{fig:alpha_dependence}(b), a
local enhancement of \(\overline{N}_y\) remains visible near
\(\lambda\simeq0.8\) for all three initial preparations. The position
of this feature depends only weakly on \(\alpha_x\), whereas its
magnitude decreases substantially as the initial breathing-mode
displacement is increased. Since the transverse mode is initially in
the vacuum state in every case, its subsequent population provides a
direct measure of the transfer of excitation generated by the
vibronic coupling.

These results show that the efficiency of transverse-mode excitation
depends on the initial wave-packet preparation, but the location of
the intermediate-slope enhancement is comparatively robust. The
reduction in \(\overline{N}_y\) for larger \(\alpha_x\) is consistent
with a reduced overlap of the displaced wave packet with the region
of strong vibronic coupling near the CI. The
geometry-dependent transverse response is therefore not restricted
to a single initial state, although its magnitude is controlled by
the initial vibrational displacement.
\subsection{Dependence on the Spontaneous-Emission Rate}
\label{sec:gamma_dependence}

We next investigate how the geometry-dependent phonon response is
affected by the spontaneous-emission rate. The initial state is fixed
to
\(\ket{\psi(0)}=\ket{\alpha_x=1,\alpha_y=0}\otimes\ket{+}\),
while the decay rate is varied around the reference value
\(\gamma=0.13~\mu\mathrm{s}^{-1}\). Specifically, we consider
\begin{equation}
\gamma
=
0.065,\;
0.130,\;
0.260
~\mu\mathrm{s}^{-1}.
\label{eq:gamma_values}
\end{equation}  All Hamiltonian
parameters and the observation interval used to calculate the
time-averaged phonon populations are kept unchanged.

\begin{figure*}
    \centering
    \includegraphics[width=\textwidth]{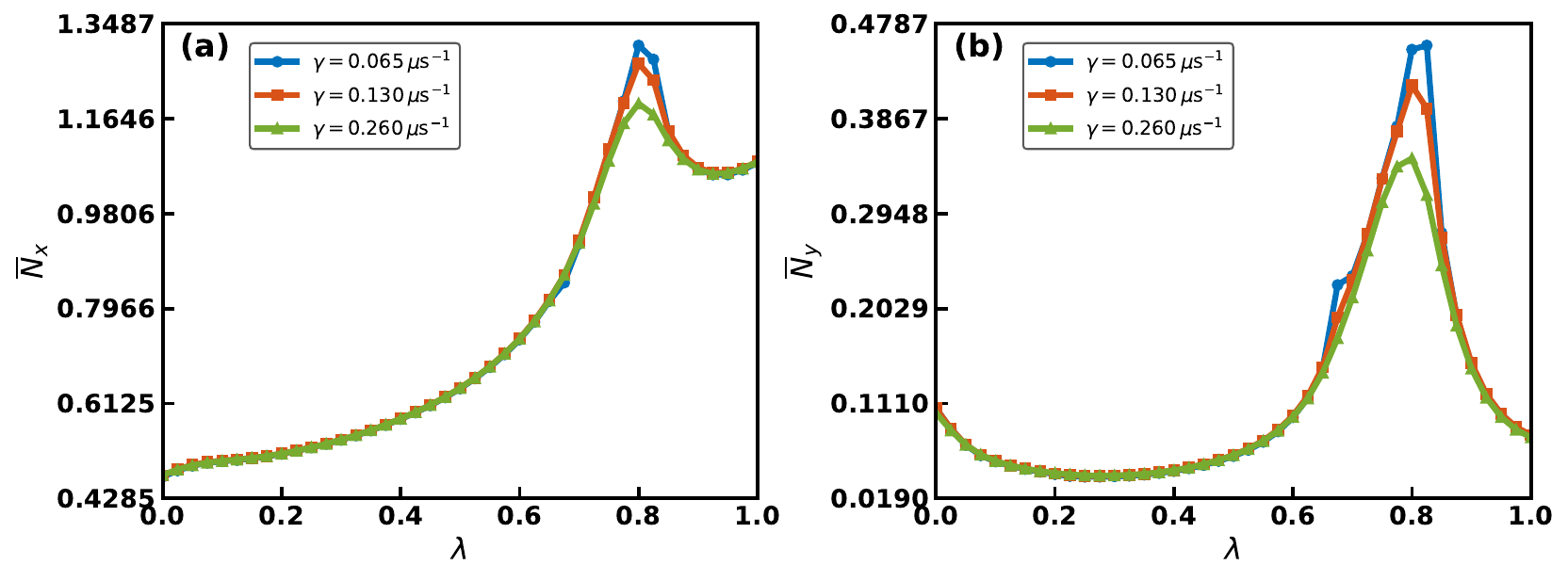}
    \caption{
    (a) Time-averaged breathing-mode population
    \(\overline{N}_x\) as a function of the slope parameter
    \(\lambda\).
    (b) Corresponding time-averaged transverse-mode population
    \(\overline{N}_y\).
    The results are shown for
    \(\gamma=0.065\), \(0.130\)  and
    \(0.260~\mu\mathrm{s}^{-1}\).
    The initial state is
    \(\ket{\psi(0)}
    =\ket{\alpha_x=1,\alpha_y=0}\otimes\ket{+}\),
    and all remaining parameters are the same as in
    Fig.~\ref{fig:lambda_open}.
    }
    \label{fig:gamma_dependence}
\end{figure*}

Figure~\ref{fig:gamma_dependence} shows the time-averaged phonon
populations as functions of the slope parameter for different
spontaneous-emission rates. Over most of the interval, the
breathing-mode population \(\overline{N}_x\) depends only weakly on
\(\gamma\). All three curves increase with \(\lambda\) and develop a
pronounced maximum near \(\lambda\simeq0.8\). Increasing the decay
rate reduces the height of this maximum, while producing only a small
change in its position.

The transverse-mode population \(\overline{N}_y\) displays an even
clearer geometry-dependent response. Starting from the peaked limit,
it initially decreases and reaches a minimum at a relatively weak
slope. It subsequently increases sharply and exhibits a pronounced
maximum near \(\lambda\simeq0.8\), before decreasing again toward the
fully sloped limit. The magnitude of this enhancement decreases
systematically as \(\gamma\) increases.

This behavior reflects the competition between coherent vibronic
transfer and electronic relaxation. A larger spontaneous-emission
rate shortens the time during which the spin--phonon couplings can
transfer excitation into the vibrational modes and therefore reduces
the generated phonon populations. However, the weak dependence of
the peak position on \(\gamma\) indicates that the characteristic
intermediate geometry is primarily determined by the coherent
Hamiltonian rather than by dissipation. Spontaneous emission mainly
controls the magnitude of the response.

\section{Conclusion}
\label{conclusions}

We have investigated coherent and dissipative vibronic dynamics near
a CI engineered with two trapped Rydberg ions.
Starting from the established Hamiltonian for the sloped geometry, we
constructed an open-system description in which each ion undergoes
independent spontaneous emission from its Rydberg state to the ground
state. This formulation allowed us to follow the electronic
relaxation together with the dynamics of the relative breathing mode
and the transverse center-of-mass mode.

Our results demonstrate that the phonon response is strongly
dependent on the geometry of the CI. In the closed
system, the population of the initially unoccupied transverse mode
varies nonmonotonically with the slope parameter and reaches a
pronounced maximum at an intermediate geometry. The close
correspondence between this maximum and the enhanced participation
ratio of the initial state supports the interpretation that
multistate vibronic mixing underlies the transverse response. The
breathing-mode population instead increases overall as the CI is
tilted. In the open system, both residual phonon populations develop
pronounced maxima in approximately the same intermediate region. The
persistence of the transverse-mode maximum in the absence of
spontaneous emission shows that the feature is already generated by coherent vibronic
dynamics and is not created by dissipation.

Spontaneous emission reshapes the vibrational response and converts
the preceding electronic--vibrational dynamics into a persistent
motional signature. After the electronic population has relaxed
predominantly to \(\ket{gg}\), the spin--phonon couplings become
inactive, while the generated phonon populations remain stored in the
two modes because direct vibrational damping is neglected. Increasing
the spontaneous-emission rate suppresses the magnitude of the
intermediate-slope enhancement but produces only a weak change in its
position over the range considered. This behavior suggests
that the characteristic geometry primarily reflects the coherent
vibronic structure, whereas dissipation mainly controls the amount of
excitation retained after electronic relaxation.

The initially unoccupied transverse mode provides a particularly
clear signature of this geometry-dependent transfer. The CI slope therefore provides a sensitive means of modifying the
redistribution of excitation between the electronic and vibrational
degrees of freedom.
These findings demonstrate that motional observables can retain
information about nonadiabatic dynamics after electronic relaxation
and suggest a practical route for probing open-system
CI physics with trapped Rydberg ions. Future work could examine finite-temperature motion, direct
vibrational damping, photon-recoil effects, and a level-resolved
analysis of the coherent interference pathways associated with the
intermediate-slope enhancement. {Future work could combine the present
dissipative model with quantum optimal control.
Optimizing the time dependence of the laser-induced
spin--phonon coupling could enhance the desired vibrational
response and improve its robustness against spontaneous
emission.}
\bibliographystyle{apsrev4-2}
\bibliography{references}
\end{document}